\documentclass[aps,prd,reprint,amsmath,amsfonts]{revtex4-2}
\usepackage[T1]{fontenc}
\usepackage{lmodern}
\usepackage{microtype}
\usepackage[hidelinks,pdfusetitle]{hyperref}

\newcommand{\kt}{\widetilde{\kappa}}
\newcommand{\dd}{\mathrm{d}}

\begin{document}

\title{Comment on ``Circular acceleration in Minkowski spacetime:\\ thermality versus finite size''}
\author{Ricardo A. Mosna}
\email{mosna@unicamp.br}
\affiliation{Instituto de F\'isica Gleb Wataghin, Universidade Estadual de Campinas, 13083-859, Campinas, S\~ao Paulo, Brazil}

\begin{abstract}
Bunney and Louko studied the response of a derivative-coupled detector
on a circular orbit inside a Dirichlet disk. Their numerical estimates
for the vacuum and thermal coefficients of the leading resonant
corrections at large disk radius were consistent with $\kappa=1/5$ and
$\kt=1/2$, respectively. Using the heat kernel of an auxiliary Neumann disk, we
confirm $\kt=1/2$ and prove $\kappa<1/5$, obtaining $\kappa\simeq0.199206$
from an integral representation. We relate both resonance weights to the change the wall induces in the
equal-time correlations of the field gradient at the center of the disk.
At fixed positive temperature, we show that the static part of the
gradient correlation sets the leading thermal resonance weight. Along the
detector's circular trajectory, the angular dependence of the static
dipole term appears as an oscillation at the orbital frequency.
\end{abstract}
\maketitle

Bunney and Louko~\cite{BunneyLouko} studied a derivative-coupled
Unruh--DeWitt detector on a circular orbit inside a Dirichlet disk,
with a massless scalar field in $(2+1)$-dimensional Minkowski spacetime.
As the disk radius $a$ increases at fixed orbital radius $R$ and angular
frequency $\Omega$, the leading boundary corrections to the stationary
response at nonzero gap are concentrated, in the distributional sense,
at $\bar E=\pm\Omega$, where
$\bar E$ is the gap with respect to laboratory time. The vacuum and thermal
resonance weights involve two convergent sums over the positive zeros of
$J_1$, the Bessel function of the first kind of order one. In their
conclusions, Bunney and Louko single out the two constants as a
``mathematical curiosity'': their numerical
results were consistent with $\kappa=1/5$ and $\kt=1/2$, respectively.

Using the heat kernel of an auxiliary Neumann disk, we obtain analytic
expressions for both constants:
\begin{equation}\label{eq:results}
 \kt=\frac12,\qquad
 \kappa=\frac1{12\pi}\int_0^\infty\frac{x^2}{I_1(x)^2}\,\dd x<\frac15.
\end{equation}
Here $I_1$ is the modified Bessel function of the first kind of order one.

Why does the Neumann heat kernel enter a problem with a Dirichlet wall?
The dipoles that Bunney and Louko identified in the resonant response
are also the only Dirichlet modes with nonzero gradients at the center
of the disk. In Sec.~III we show how these gradients connect the
Neumann calculation at the center to the resonance weights measured
on the orbit.

We use units $\hbar=c=k_B=1$.

\section{Two constants from one heat kernel}

Let $q_n=j_{1,n}$ be the $n$th positive zero of $J_1$ and
set $w_n=J_2(q_n)^{-2}$. We write
\begin{equation}\label{eq:Psi}
 \Psi(s)=\sum_{n\geq1}w_ne^{-sq_n},\qquad s>0.
\end{equation}
Appendix~\ref{app:matching} derives the following limits from the
two absolutely convergent sums in Eqs.~(III.5) and (III.12)
of Ref.~\cite{BunneyLouko}:
\begin{subequations}\label{eq:finiteparts}
\begin{align}
 2\kt&=\lim_{s\to0^+}\left[\frac1{2s^2}-\Psi(s)\right],\label{eq:fp0}\\
 4\kappa&=\lim_{s\to0^+}\left[\frac1{s^3}+\Psi'(s)\right].\label{eq:fp1}
\end{align}
\end{subequations}

The same zeros $q_n$ determine the nonconstant radial Neumann modes:
since $J_0'=-J_1$, the function $J_0(q_nr)$ has zero radial derivative
at $r=1$ and is an eigenfunction of the Neumann Laplacian
$L=-\Delta_N$ on the unit disk.
The Bessel recurrences give $J_2(q_n)=-J_0(q_n)$~\cite{DLMF}.
The squared norm of this mode is
\begin{equation}\label{eq:norm}
 2\pi\int_0^1 rJ_0(q_nr)^2\,\dd r=\pi J_0(q_n)^2.
\end{equation}
The normalized mode therefore has weight $w_n/\pi$ at the center,
where all nonradial modes vanish. Including the normalized constant
mode $\pi^{-1/2}$, we obtain the heat kernel
\begin{equation}\label{eq:heat}
 K_N(t;0,0)=\frac1\pi\left(1+\sum_{n\geq1}w_ne^{-tq_n^2}\right).
\end{equation}
To isolate the effect of the boundary, we subtract the plane heat kernel
and define
\begin{equation}\label{eq:D}
 D(t)=K_N(t;0,0)-\frac1{4\pi t}.
\end{equation}
At short diffusion times, heat released near the center of the disk
barely reaches the wall. By the principle of \emph{not feeling the
boundary}, the Neumann and free heat kernels differ by $O(e^{-c/t})$
as $t\to0^+$ for some $c>0$, uniformly for both arguments near the
center (see, e.g., Theorem~1.1 of Ref.~\cite{LiStrohmaier}). At the
center this gives $D(t)=O(e^{-c/t})$. At long times, only the constant
mode survives, so $D(t)\to1/\pi$ as $t\to\infty$.
These two limits ensure that
\begin{equation}\label{eq:moments}
 \int_0^\infty |D(t)|\bigl(t^{-3/2}+t^{-5/2}\bigr)\,\dd t<\infty.
\end{equation}

To recover $\Psi(s)$ from the heat kernel, we use the subordination identity
\begin{equation}\label{eq:subordination}
 e^{-sq}=\frac{s}{2\sqrt\pi}\int_0^\infty
 t^{-3/2}e^{-s^2/(4t)}e^{-tq^2}\,\dd t
\end{equation}
valid for $s>0$ and $q\geq0$. Applying it to Eq.~\eqref{eq:heat} gives
\begin{equation}\label{eq:master}
 \Psi(s)=\frac1{2s^2}-1+
 \frac{\sqrt\pi s}{2}\int_0^\infty
 D(t)t^{-3/2}e^{-s^2/(4t)}\,\dd t.
\end{equation}
The constant term $-1$ comes from the Neumann zero mode omitted
from $\Psi$. It fixes $\kt$ through Eq.~\eqref{eq:fp0}. To determine
$\kappa$, we need the coefficient of $s$, which depends on the
boundary correction over all diffusion times.

Equation~\eqref{eq:moments} allows us to take the limits. With
$\eta=s^2/(4t)$, the inequalities $|e^{-\eta}-1|\leq\eta$ and
$|(1-2\eta)e^{-\eta}-1|\leq3\eta$ control the last term in
Eq.~\eqref{eq:master} and its derivative separately.
Substitution in Eq.~\eqref{eq:finiteparts} gives
\begin{equation}\label{eq:heatresult}
 \kt=\frac12,\qquad
 \kappa=\frac{\sqrt\pi}{8}\int_0^\infty D(t)t^{-3/2}\,\dd t.
\end{equation}
The same estimates give the expansions
\begin{subequations}\label{eq:Psisummary}
\begin{align}
 \Psi(s)&=\frac1{2s^2}-2\kt+4\kappa s+O(s^3),\\
 \Psi'(s)&=-\frac1{s^3}+4\kappa+O(s^2).
\end{align}
\end{subequations}

\section{Integral and analytic bound}

The Neumann resolvent lets us express the moment in
Eq.~\eqref{eq:heatresult} directly in terms of Bessel functions.
For $\mu>0$, the kernel of $(L+\mu^2)^{-1}$, with its source at
the center of the unit disk, is
\begin{equation}\label{eq:NeumannGreen}
 G_N(\mu;r,0)=\frac1{2\pi}
 \left[K_0(\mu r)+\frac{K_1(\mu)}{I_1(\mu)}I_0(\mu r)\right].
\end{equation}
Here $I_\nu$ and $K_\nu$ are the modified Bessel functions. We have added
to the plane Green function a term that is regular at the origin and
enforces the Neumann condition at $r=1$, as follows from
$K_0'=-K_1$ and $I_0'=I_1$. Subtracting the plane contribution and
taking $r\to0^+$ gives the Laplace transform of the boundary correction
(the interior heat-kernel estimate is locally uniform near the center),
\begin{equation}\label{eq:laplace}
 \int_0^\infty e^{-\mu^2t}D(t)\,\dd t
 =\frac1{2\pi}\frac{K_1(\mu)}{I_1(\mu)}.
\end{equation}
We now multiply by $\mu^2$ and integrate over $\mu>0$. The absolute
integrability in Eq.~\eqref{eq:moments} justifies exchanging the
integrals. Since $\int_0^\infty\mu^2e^{-t\mu^2}\,\dd\mu
=\sqrt\pi/(4t^{3/2})$, Eq.~\eqref{eq:heatresult} becomes
\begin{equation}\label{eq:kappaintegrals}
 \kappa=\frac1{4\pi}\int_0^\infty x^2\frac{K_1(x)}{I_1(x)}\,\dd x
 =\frac1{12\pi}\int_0^\infty\frac{x^2}{I_1(x)^2}\,\dd x.
\end{equation}
For the second form, we integrate by parts using the Wronskian
identity~\cite{DLMF}
\begin{equation}\label{eq:wronskian}
 \left(\frac{K_1(x)}{I_1(x)}\right)'=-\frac1{xI_1(x)^2}.
\end{equation}
The boundary term $x^3K_1(x)/(3I_1(x))$ vanishes at both endpoints.
The resulting integrand $x^2/I_1(x)^2$ behaves as
$4-x^2+O(x^4)$ as $x\to0^+$ and
$2\pi x^3e^{-2x}[1+O(x^{-1})]$ as $x\to\infty$.

Resolving the small difference between $\kappa$ and $1/5$ by direct
summation of Eq.~(III.5) of Ref.~\cite{BunneyLouko}, reproduced in
Eq.~\eqref{eq:kappadef}, requires subtracting large, nearly equal terms
within each summand. The
positive integrands in Eq.~\eqref{eq:kappaintegrals} avoid this
cancellation, and numerical integration of either gives
\begin{equation}\label{eq:numeric}
 \kappa\simeq0.1992060431.
\end{equation}
The second form in Eq.~\eqref{eq:kappaintegrals} also makes the strict
bound possible without numerical integration: with $K_1$ eliminated,
it suffices to keep the first four terms of the positive series for $I_1$
in the denominator (Appendix~\ref{app:bound}).

\section{Gradient correlations and resonance weights}

The detector never passes through the center of the disk. But when
$R/a$ is small, the center is a natural point about which to expand both
spatial arguments of the wall correction to the field's two-point
function. The detector couples to the laboratory-time derivative of
the field along the orbit~\cite{BunneyLouko}. In the spatial expansion,
the mixed quadratic term is the first to depend on the relative angle.
One spatial derivative in each argument picks out its coefficient.
As we show below, the equal-time value of this coefficient sets the
leading dipole amplitude in both the thermal and vacuum cases. We denote this coefficient by $\mathcal{C}_{ij}$:
it is the scalar-field gradient correlation
$\langle\partial_i\Phi\,\partial_j\Phi\rangle$ at the center, with the
plane contribution subtracted before coincidence.

At fixed inverse temperature $\beta$, the leading wall correction to the
equal-time gradient correlation at the center comes from the zero
Matsubara frequency. Let $z=x_1+ix_2$ and $w=x'_1+ix'_2$ be the two
spatial arguments. The disk-minus-plane static Green function is
$(2\pi)^{-1}\log|1-z\overline w/a^2|$, with an additive constant omitted
because it drops out of the derivative coupling. Expanding the logarithm
gives the mixed term through $\operatorname{Re}(z\overline w)=
\mathbf x\cdot\mathbf x'$. On the orbit, $z=Re^{i\Omega u}$ and $w=R$,
with $u=t-t'$ the laboratory-time interval. For fixed $R$ and
$\Omega>0$ with $R\Omega<1$, multiplying the Green-function difference
by the Matsubara weight $1/\beta$ gives
\begin{align}\label{eq:staticOrbit}
 b_a^{(0)}(u)
 &=\frac{1}{2\pi\beta}\log\left|1-\frac{R^2}{a^2}e^{i\Omega u}\right|
 \nonumber\\*
 &=-\frac{R^2}{2\pi\beta a^2}\cos(\Omega u)+O(a^{-4}).
\end{align}
Although the Green function is static, its restriction to the orbit
oscillates. The first cosine harmonic has coefficient
$R^2\mathcal{C}_{xx}^{(0)}(\beta,a)$, where the superscript $(0)$ denotes the
zero Matsubara frequency.

The vacuum correlation, by contrast, depends on time even at fixed
spatial points.
Scale invariance gives the disk-minus-plane Wightman function as
$B_a(u;\mathbf x,\mathbf x')=a^{-1}B_1(u/a;\mathbf x/a,\mathbf x'/a)$.
At fixed $u$ and fixed orbit, the arguments of $B_1$ tend to zero as
$a$ grows while the angle $\Omega u$ stays fixed. To find the leading
angle-dependent term, we expand $B_1$ about the origin, where the
disk-minus-plane correlation is smooth.

The equal-time vacuum correlation already distinguishes the disk
from the plane, even though the field commutators agree near the center
until a signal has had time to reach the wall and return. Subtracting
the plane thus cancels the antisymmetric part of the Wightman function
in this region. The same subtraction removes the common short-distance
singularity from the equal-time data. To evolve these smooth data by
the wave equation, we also need the initial time derivative. It vanishes:
the symmetrized correlations are even in $u$, and the equal-time
field--momentum commutator is the same in both geometries. The local
evolution therefore preserves smoothness and evenness in $u$.

Isotropy rules out linear spatial terms, and evenness in $u$ rules out
mixed time--space terms in the quadratic Taylor polynomial. The terms involving either position alone are
constant along the circle. The purely temporal Taylor term, treated as
a polynomial in $u$, has a Fourier transform supported only at zero gap.
By isotropy, the mixed spatial term is
\begin{equation}\label{eq:orbitdipole}
 x^i(u)x^j(0)\,\mathcal{C}_{ij}^{\mathrm{vac}}(a)
 =R^2\mathcal{C}_{xx}^{\mathrm{vac}}(a)\cos(\Omega u).
\end{equation}
The detector's time derivatives along the orbit act on this cosine.
The expansion at fixed $u$ identifies its amplitude in the field
correlation, but the stationary response involves a Fourier integral
over all $u$. For the distributional limit we use the result of
Bunney and Louko.

\subsection*{Vacuum and thermal resonance weights}

To calculate $\mathcal{C}_{ij}$, we need only the $m=\pm1$ Dirichlet modes,
the dipoles identified with the leading resonances in
Apps.~B and C of Ref.~\cite{BunneyLouko}. The real dipole profiles
$J_1(q_nr/a)\cos\theta$ and
$J_1(q_nr/a)\sin\theta$ are proportional to the Cartesian derivatives
of the radial Neumann mode $J_0(q_nr/a)$. Their gradients at the center
lie along the Cartesian axes, so the cross components vanish. The
normalized dipole pair gives $q_n^2w_n/(2\pi a^4)$ for either diagonal
component. Let $K_{D,a}$ and $K_{N,a}$ be the Dirichlet and Neumann
heat kernels for radius $a$. By Eq.~\eqref{eq:heat}, the same weight
multiplies $e^{-tq_n^2/a^2}$ in $-\partial_t K_{N,a}(t;0,0)/2$. Thus
\begin{equation}\label{eq:bridge}
 \left.\partial_i\partial_{j'}K_{D,a}(t;\mathbf x,\mathbf x')\right|_{0,0}
 =-\frac{\delta_{ij}}2\,\partial_tK_{N,a}(t;0,0).
\end{equation}
The derivative with respect to $t$ removes the constant Neumann mode.

Let $\xi$ denote Euclidean frequency. For $\xi\ne0$, let
$R_{D,a}$ be the kernel of $(-\Delta_{D,a}+\xi^2)^{-1}$ and $R_0$
its plane counterpart. The plane kernels obey the same identity
\eqref{eq:bridge}, so subtracting the plane leaves
$-\delta_{ij}D_a'(t)/2$ on the right, with $D_a(t)=a^{-2}D(t/a^2)$.
In the Laplace transform with weight $e^{-\xi^2t}$, we can move the
derivative onto the exponential: $D_a$ vanishes as $t\to0^+$ and
is bounded at infinity. The Neumann resolvent in
Eq.~\eqref{eq:laplace} then gives the wall correction
\begin{subequations}\label{eq:DirichletGreen}
\begin{align}
 H_{ij}(\xi;a)
 &:=\left.\partial_i\partial_{j'}[R_{D,a}-R_0](\xi;\mathbf x,\mathbf x')\right|_{0,0}
 \nonumber\\*
 &=-\frac{\delta_{ij}}{4\pi a^2}\,Q(a|\xi|),\label{eq:H}\\
 Q(x)&=x^2\frac{K_1(x)}{I_1(x)},\qquad Q(0)=2.\label{eq:Q}
\end{align}
\end{subequations}
At $\xi=0$ we take the continuous extension. The constant Neumann mode,
though removed by the derivative in Eq.~\eqref{eq:bridge}, sets the
long-time limit of $D_a(t)$ and hence the zero-frequency value $Q(0)$.
The vacuum correlation is obtained by integrating over $\xi$:
\begin{equation}\label{eq:Cvac}
 \mathcal{C}_{ij}^{\mathrm{vac}}(a)
 =\int_{\mathbb R}\frac{\dd\xi}{2\pi}H_{ij}(\xi;a)
 =-\frac{\delta_{ij}\kappa}{\pi a^3}.
\end{equation}
At inverse temperature $\beta$, the disk-minus-plane gradient
correlation at the center is
$\beta^{-1}\sum_{\ell\in\mathbb Z} H_{ij}(2\pi\ell/\beta;a)$.
At fixed $\beta$, the nonzero Matsubara terms are exponentially small
as $a\to\infty$, since $Q(x)$ decays exponentially for large $x$.
To leading order, only the static contribution remains:
\begin{equation}\label{eq:Cstatic}
 \mathcal{C}_{ij}^{(0)}(\beta,a)=\frac{H_{ij}(0;a)}{\beta}
 =-\frac{\delta_{ij}\kt}{\pi\beta a^2}.
\end{equation}
Multiplying $\mathcal{C}_{xx}^{(0)}(\beta,a)$ by $R^2$ recovers the cosine
coefficient in Eq.~\eqref{eq:staticOrbit}. Since $Q$ is positive, the wall reduces
the variance of each Cartesian gradient component in both cases.
The two resonance coefficients come from the same function $Q$:
\begin{equation}\label{eq:Qconstants}
 \kappa=\frac1{4\pi}\int_0^\infty Q(x)\,\dd x,
 \qquad \kt=\frac{Q(0)}4.
\end{equation}
The static term keeps the factor $a^{-2}$ in Eq.~\eqref{eq:H},
whereas the vacuum integral brings in a further $a^{-1}$ through
$x=a|\xi|$. In App.~C of Ref.~\cite{BunneyLouko}, Bunney and Louko
traced the slower thermal decay to the low-frequency behavior of the
Planck factor.
In the mode sums, the same distinction appears in the weights: a
mode of wave number $k$ carries $1/(\beta k^2)$ in the static
covariance and $1/(2k)$ in vacuum, accounting for the extra power
of $q_n$ in the vacuum sum.

For both the vacuum and thermal contributions, we use the distributional
limits established in Eqs.~(III.6) and (III.13) of Ref.~\cite{BunneyLouko}.
The Fourier transform of the cosine gives
weight $\pi$ at each of $\bar E=\pm\Omega$, while the time derivatives
along the orbit supply the factor $\bar E^2$. Their thermal result is the
excess over vacuum. The vacuum boundary correction is of order $a^{-3}$,
so taking this excess leaves the leading $a^{-2}$ thermal weight
unchanged.

Equations~\eqref{eq:Cvac} and \eqref{eq:Cstatic} identify the
coefficients of $\delta(|\bar E|-\Omega)$ found in Ref.~\cite{BunneyLouko}
with the Fourier weights of the local dipole term:

\begin{align}\label{eq:peakweights}
 \pi R^2\bar E^2\mathcal{C}_{xx}^{\mathrm{vac}}(a)
  &=-\frac{\kappa R^2\bar E^2}{a^3},\nonumber\\*
 \pi R^2\bar E^2\mathcal{C}_{xx}^{(0)}(\beta,a)
  &=-\frac{\kt R^2\bar E^2}{\beta a^2}.
\end{align}
The resonance at the orbital frequency thus probes the dipole
correlations modified by the wall: integrated over Euclidean frequencies
in vacuum, and evaluated at zero frequency in the leading thermal term.

\begin{acknowledgments}
I thank Cameron R. D. Bunney and Jorma Louko for helpful correspondence
and their examination of the heat-kernel argument.
R.A.M. was partially supported by Conselho Nacional de Desenvolvimento
Cient\'ifico e Tecnol\'ogico (CNPq, Brazil) under Grant No.~316780/2023-5 and by
Funda\c{c}\~ao de Amparo \`a Pesquisa do Estado de S\~ao Paulo (FAPESP) under
Grant No.~2024/00923-6.
ChatGPT assisted, at the author's direction, with
derivations, symbolic checks of the bound, scientific interpretation, and drafting.
\end{acknowledgments}

\appendix
\section{Identification with the original sums}\label{app:matching}

Bunney and Louko~\cite{BunneyLouko} define the two constants by
the following sums, with $b_n=\pi(n+1/4)$. All sums over $n$ in
this appendix start at $n=1$.
\begin{subequations}\label{eq:original}
\begin{align}
 4\kappa={}&\sum_{n\geq1}
 \left(\frac{\pi b_n^2}{2}-\frac{3\pi}{16}-q_nw_n\right)
 \nonumber\\*
 &+\frac{\pi(5\pi^2-18)}{128},\label{eq:kappadef}\\*
 2\kt={}&\sum_{n\geq1}\left(\frac{\pi b_n}{2}-w_n\right)
 +\frac{23\pi^2-36}{192}.\label{eq:tildedef}
\end{align}
\end{subequations}
In each series, the full expression in parentheses is one summand.
The McMahon expansion~\cite{DLMF} and the normalization asymptotics
in Appendix~A of Ref.~\cite{BunneyLouko} give
\begin{subequations}\label{eq:asymptotics}
\begin{align}
 q_n&=b_n-\frac3{8b_n}+O(b_n^{-3}),\\
 w_n&=\frac{\pi b_n}{2}+O(b_n^{-3}),\\
 q_nw_n&=\frac{\pi b_n^2}{2}-\frac{3\pi}{16}+O(b_n^{-2}).
\end{align}
\end{subequations}
These estimates show that both series in Eq.~\eqref{eq:original}
converge absolutely.

The equally spaced $b_n$ give an explicit exponential sum, so we
first use the cutoff $e^{-sb_n}$. The switch to $e^{-sq_n}$ will
cancel a finite term and a pole left by that cutoff. The reference
sum is
\begin{align}\label{eq:G}
 G(s)&:=\sum_{n\geq1}e^{-sb_n}
 =\frac{e^{-5\pi s/4}}{1-e^{-\pi s}}\nonumber\\*
 &=\frac1{\pi s}-\frac34+\frac{23\pi}{96}s
 -\frac{5\pi^2}{128}s^2+O(s^3).
\end{align}
All cutoff limits below are taken as $s\to0^+$. Denote the additive constants
in Eq.~\eqref{eq:original} by
\[
 c_0=\frac{23\pi^2-36}{192},\qquad
 c_1=\frac{\pi(5\pi^2-18)}{128}.
\]
At fixed $s>0$, multiplying the full summands in
Eq.~\eqref{eq:original} by $e^{-sb_n}$ makes their terms separately
summable. Expressing the reference sums in terms of $G$ and its derivatives,
we obtain by dominated convergence
\begin{subequations}\label{eq:regulateddefinitions}
\begin{align}
 \sum_nw_ne^{-sb_n}
 &=-\frac\pi2G'(s)-2\kt+c_0+o(1),\label{eq:regulated0}\\
 \sum_nq_nw_ne^{-sb_n}
 &=\frac\pi2G''(s)-\frac{3\pi}{16}G(s)\nonumber\\*
 &\quad-4\kappa+c_1+o(1).\label{eq:regulated1}
\end{align}
\end{subequations}
The regular part of $G$ is analytic at $s=0$. Differentiating
Eq.~\eqref{eq:G} gives
\begin{subequations}\label{eq:referencesums}
\begin{align}
 -\frac\pi2G'(s)
 &=\frac1{2s^2}-\frac{23\pi^2}{192}+O(s),\\
 \frac\pi2G''(s)-\frac{3\pi}{16}G(s)
 &=\frac1{s^3}-\frac3{16s}-c_1+O(s).
\end{align}
\end{subequations}
Substitution in Eq.~\eqref{eq:regulateddefinitions} gives
\begin{subequations}\label{eq:bcutoff}
\begin{align}
 \sum_nw_ne^{-sb_n}
 &=\frac1{2s^2}-2\kt-\frac3{16}+o(1),\\
 \sum_nq_nw_ne^{-sb_n}
 &=\frac1{s^3}-\frac3{16s}-4\kappa+o(1).
\end{align}
\end{subequations}
To change the cutoff to $e^{-sq_n}$, define
\begin{equation}\label{eq:cutoffdifferences}
 \begin{aligned}
 \Delta_0(s)&=\sum_nw_n(e^{-sq_n}-e^{-sb_n}),\\
 \Delta_1(s)&=\sum_nq_nw_n(e^{-sq_n}-e^{-sb_n}).
 \end{aligned}
\end{equation}
With $\delta_n=b_n-q_n$, we have
\begin{equation}\label{eq:cutoffidentity}
 e^{-sq_n}-e^{-sb_n}=e^{-sb_n}(e^{s\delta_n}-1).
\end{equation}
Equation~\eqref{eq:asymptotics} gives $\delta_n=O(b_n^{-1})$ and
\begin{equation}\label{eq:products}
 \begin{aligned}
 w_n\delta_n&=\frac{3\pi}{16}+O(b_n^{-2}),\\
 q_nw_n\delta_n&=\frac{3\pi b_n}{16}+O(b_n^{-1}).
 \end{aligned}
\end{equation}
Enlarging the constants to include the low modes makes these bounds
valid for all $n\geq1$. Since $\delta_n$ is bounded, Taylor's formula
gives, for $0<s\leq s_0$,
\begin{equation}\label{eq:taylorshift}
 \begin{aligned}
 |e^{s\delta_n}-1-s\delta_n|
 &\leq\frac{s^2\delta_n^2}{2}e^{s|\delta_n|}\\
 &\leq C s^2\delta_n^2.
 \end{aligned}
\end{equation}
Here and below, $C$ is independent of $n$ and $s$ and may change
from one estimate to the next. Substituting the linear term in
Eq.~\eqref{eq:cutoffidentity} and using Eq.~\eqref{eq:products}, we find
\begin{subequations}\label{eq:shift}
\begin{align}
 \Delta_0(s)&=\frac{3\pi s}{16}G(s)+R_0(s),\label{eq:shift0}\\
 \Delta_1(s)&=-\frac{3\pi s}{16}G'(s)+R_1(s).\label{eq:shift1}
\end{align}
\end{subequations}
The remainders have two contributions: the errors in
Eq.~\eqref{eq:products}, multiplied by $s$, and the Taylor remainder
bounded in Eq.~\eqref{eq:taylorshift}. Since
$w_n\delta_n^2=O(b_n^{-1})$ and $q_nw_n\delta_n^2=O(1)$, we obtain
\begin{equation}\label{eq:remainder0}
 |R_0(s)|\leq C\left[
 s\sum_n b_n^{-2}e^{-sb_n}
 +s^2\sum_n b_n^{-1}e^{-sb_n}\right],
\end{equation}
and
\begin{equation}\label{eq:remainder1}
 |R_1(s)|\leq C\left[
 s\sum_n b_n^{-1}e^{-sb_n}+s^2G(s)\right].
\end{equation}
Since $\sum_n b_n^{-2}<\infty$, $G(s)=O(s^{-1})$, and
\begin{align*}
 \sum_n b_n^{-1}e^{-sb_n}
 &\leq-\frac1\pi\log(1-e^{-\pi s})\\
 &=O(|\log s|),
\end{align*}
the remainder bounds give $R_0(s)=O(s)$ and
$R_1(s)=O(s|\log s|)$. Equation~\eqref{eq:shift} then becomes
\begin{subequations}\label{eq:shiftlimits}
\begin{align}
 \Delta_0(s)&=\frac3{16}+O(s),\\
 \Delta_1(s)&=\frac3{16s}+O(s|\log s|).
\end{align}
\end{subequations}
The second shift has no finite constant, since
$sG'(s)=-1/(\pi s)+O(s)$.

For $s>0$, the differentiated series converges locally uniformly, so
$-\Psi'(s)=\sum_nq_nw_ne^{-sq_n}$. Adding
Eq.~\eqref{eq:shiftlimits} to Eq.~\eqref{eq:bcutoff} cancels the
extra terms and yields
\begin{subequations}\label{eq:matched}
\begin{align}
 \Psi(s)&=\frac1{2s^2}-2\kt+o(1),\\
 -\Psi'(s)&=\frac1{s^3}-4\kappa+o(1).
\end{align}
\end{subequations}
This proves both limits in Eq.~\eqref{eq:finiteparts}.

\section{An analytic upper bound for \texorpdfstring{$\kappa$}{kappa}}\label{app:bound}

We bound the Bessel-function denominator by keeping the first four
terms of the positive series for $I_1$~\cite{DLMF}. The cubic $(1+x^2/24)^3$ matches the expansion of $2I_1(x)/x$
through order $x^4$, which motivates the rescaling $t=x/\sqrt{24}$.
For $x>0$, the four retained terms give
\begin{align}\label{eq:Ibound}
 \frac{I_1(x)}{x/2}
 &>1+\frac{x^2}{8}+\frac{x^4}{192}+\frac{x^6}{9216}\nonumber\\*
 &=(1+t^2)^3+\frac{t^6}{2}.
\end{align}
To bound the reciprocal square, we use
$(1+z)^{-2}\leq1-2z+3z^2$ for $z\geq0$. Multiplying by $(1+z)^2$
leaves the nonnegative difference $4z^3+3z^4$, which proves the
inequality. Substituting this estimate with $z=t^6/[2(1+t^2)^3]$ in
Eq.~\eqref{eq:kappaintegrals} gives
\begin{align}\label{eq:boundintegral}
 \kappa<\frac{\sqrt{24}}{3\pi}\int_0^\infty
 \biggl[&\frac1{(1+t^2)^6}-\frac{t^6}{(1+t^2)^9}\nonumber\\*
 &+\frac{3t^{12}}{4(1+t^2)^{12}}\biggr]\,\dd t.
\end{align}
Inside the brackets, the three terms integrate to
$63\pi/512$, $-45\pi/65536$, and $189\pi/4194304$, respectively.
This gives
\begin{equation}\label{eq:certifiedbound}
 \kappa<\frac{171135\sqrt6}{2097152}<\frac15.
\end{equation}
The last inequality follows from the exact comparison
$2^{42}-150(171135)^2=4968277354>0$.


\begin{thebibliography}{4}
\bibitem{BunneyLouko}
C. R. D. Bunney and J. Louko,
\emph{Circular acceleration in Minkowski spacetime: thermality versus finite size},
\href{https://arxiv.org/abs/2609.25277v1}{arXiv:2609.25277v1 [gr-qc]} (2026).

\bibitem{DLMF}
\emph{NIST Digital Library of Mathematical Functions},
\url{https://dlmf.nist.gov/}.

\bibitem{LiStrohmaier}
L. Li and A. Strohmaier,
\emph{Heat kernel estimates for general boundary problems},
\href{https://doi.org/10.4171/JST/147}{J. Spectr. Theory \textbf{6}, 903--919 (2016)}.
\end{thebibliography}
\end{document}